\documentclass[10pt,a4paper]{article}

\usepackage[T1]{fontenc}
\usepackage[utf8]{inputenc}
\usepackage[english]{babel}
\usepackage{lmodern}
\usepackage[margin=2cm]{geometry}
\usepackage{microtype}
\usepackage{setspace}
\usepackage{amsmath,amssymb,amsthm}
\usepackage{bm}
\usepackage{graphicx}
\usepackage{booktabs}
\usepackage{array}
\usepackage{multirow}
\usepackage{threeparttable}
\usepackage{caption}
\usepackage{subcaption}

\usepackage{authblk}
\usepackage[authoryear,round]{natbib}
\usepackage[colorlinks=true,linkcolor=blue,citecolor=blue,urlcolor=blue]{hyperref}

\title{Sharp bounds and Sensitivity Analyses for Principal Stratum Estimands in Early Biomarker Responders}

\author[1]{Arianna Nuti\thanks{Corresponding author:
arianna.nuti@unifi.it}}
\author[2]{Bj\"orn Bornkamp}
\author[3]{Tianmeng Lyu}
\author[1]{Alessandra Mattei}

\affil[1]{Department of Statistics, Computer Science, Applications, University of Florence}
\affil[2]{Novartis Pharma AG}
\affil[3]{Novartis Pharmaceuticals Corporation}

\date{}

\begin{document}

\maketitle

\begin{abstract}
In clinical trials, treatment effects within early biomarker responder subgroups are of great interest, but challenging to determine. While the inferential targets underlying this question can be formalized through principal stratum estimands, their estimation necessarily relies on untestable assumptions about the unobservable cross-treatment associations among potential outcomes. We investigate how the causal effect among biomarker responders depends on this unobservable association structure. Under multivariate normality, we derive analytical expressions that support interpretable sharp bounds and sensitivity analyses for the estimand of interest. 
Although the proposed framework is developed in the specific context of biomarker responders, its implications extend more broadly to principal causal effects.
\end{abstract}


\section{Introduction}
\label{sec:Intro}

In clinical research it is of interest to assess treatment success early, for example using short-term post-treatment biomarker measurements. Typically, depending on the mechanism of the drug, the nature of the disease and the specific used biomarker, a response on an early biomarker could indicate a treatment success. A key question is hence whether a response observed on such an early biomarker translates into an enhanced treatment effect on longer-term, clinically relevant outcomes. The answer to this question provides clinically and mechanistically relevant information. But it is also of strategic interest: It could be used to inform future study designs, for example, whether to incorporate a run-in period in which all patients first receive treatment and only biomarker responders are subsequently randomized to treatment or control. Examples arise across different therapeutic areas, including cardiovascular outcome trials where LDL-cholesterol or CRP reductions may predict clinical benefit \citep{hsia2011cardiovascular, ridker2018relationship}, and oncology where early tumor response may indicate longer-term efficacy \citep{korn2017assessing}.

This question can be framed within the principal stratification framework. There the focus is on principal causal effects, that is, local causal effects within principal strata. 
Principal strata are subgroups of units defined by the joint potential values of post-treatment outcomes, which may act as effect modifiers \citep{frangakis2002principal,mealli2011refreshing,lipkovich2022using}. 
The ICH E9(R1) addendum on estimands and sensitivity analysis in clinical trials explicitly refers to principal stratification as a possible strategy for defining estimands involving post-treatment variables \citep{ICH2020}.
Recent work has further discussed the role of principal stratum strategies in drug development and clinical trials, including sensitivity analyses for unverifiable assumptions underlying identification \citep{bornkamp2021principal, wang2023sensitivity, sepin2025applying}.
Following earlier work \cite{bornkamp2020estimating}, we consider the principal stratum estimand defined as the average causal effect within the principal stratum of responders, that is, the union of principal strata comprising patients whose biomarker level under treatment would fall below a pre-specified threshold.

Principal strata are meaningful but latent subpopulations. Due to the fundamental problem of causal inference, only the potential outcome corresponding to the treatment actually received can be observed for each post-treatment variable; consequently, principal stratum membership is generally unobserved. 
In our setting, membership in the biomarker responder subgroup depends on the biomarker level under treatment, which is observed for treated patients but unobserved for patients assigned to control.
This latent nature makes principal stratification analysis particularly challenging, as identification cannot be achieved without imposing assumptions on the joint distribution of potential outcomes. In particular, identification requires assumptions on the dependence between potential outcomes defined under different treatment assignments, commonly referred to as cross-treatment correlations
\citep{angrist1996identification, mattei2023assessing, jiang2021identification}. These parameters describe the unobservable association of biomarker and clinical responses for the same patient under different treatments and play a central role in determining both principal stratum membership and the causal effect of interest.

Cross-treatment correlations are generally not nonparametrically identifiable and assumptions on them are usually untestable. The objective of this work is to assess the sensitivity of causal conclusions from a principal stratification analysis to the association structure among potential outcomes, without imposing any structural assumptions, such as monotonicity, exclusion restrictions, principal ignorability or other types of conditional independence assumptions involving  auxiliary variables. We treat correlations among potential outcomes under different treatment arms as sensitivity parameters.

Under the assumption that the joint distribution of all potential outcomes follows a multivariate normal distribution, we derive sharp bounds for the average principal causal effect for biomarker responders that are simple and interpretable.
In the Appendix, we also derive analytical expressions for the average causal effects within the four principal strata defined by dichotomizing the continuous biomarker,  which explicitly illustrate how these principal causal effects depend on the sensitivity parameters.
Although normality may appear to be a strong parametric assumption, the formula we derive provides critical insights into the role of the association structure among potential outcomes in principal stratification. These results may also guide analysts in specifying the key identifying assumptions.

\section{Methodology}
\label{sec:Methodology}

\subsection{Notation, potential outcomes and principal causal estimand}

We consider a randomized controlled trial with a binary treatment, in which a biomarker is measured at a specific point after treatment assignment and before the main clinically relevant outcome. In this type of studies, interest may be in causal effects for the subgroup of patients that would be biomarker responders if assigned to treatment.

We formalize this research question within the potential outcome framework under the stable unit treatment value assumption \citep{rubin1980randomization}. 
Let $B_i(z)$ and $Y_i(z)$  denote, respectively, the potential outcome for the post-treatment variable (e.g., the biomarker) and the primary outcome for patient $i$ under treatment assignment $z \in \{0,1\}$. We assume that both $B_i(z)$ and $Y_i(z)$ are continuous variables. Without loss of generality we assume that for both outcomes lower values indicate a better health status. The principal strata of interest are defined by the joint potential values of a binary indicator for whether the biomarker is below (or above) a pre-specified threshold, $b^\ast$. The threshold $b^\ast$ would be defined based on clinical considerations. The (basic) principal stratification with respect to this binary indicator cross-classifies patients into the following four groups:
\begin{enumerate}
    \item[$LL=$] $\{i:B_i(0)<b^*,B_i(1)<b^*\}$, patients whose biomarker levels would fall below the threshold regardless of treatment assignment;
    \item[$LH=$] $\{i:B_i(0)<b^*,B_i(1)\ge b^*\}$, patients whose biomarker levels would be below the  threshold under control but would be equal to or above the threshold under treatment;
  \item[$HL=$] $\{i:B_i(0)\ge b^*,B_i(1)<b^*\}$, patients whose biomarker levels would be below the  threshold under treatment but would be equal to or above the threshold under control;
    \item[$HH=$] $\{i:B_i(0)\ge b^*,B_i(1)\ge b^*\}$, patients whose biomarker levels would be equal to or above the threshold regardless of treatment assignment.
\end{enumerate}
Let $G_i$ denote the principal stratum membership of unit $i$ with $G_i \in \{LL,LH, HL, HH\}$. Under the assumption that lower biomarker levels indicate a better health status, biomarker responders are patients who belong to the union of the principal strata $HL$ and $LL$: Biomarker responders $= \{i: B_i(1) < b^\ast\} = LL \cup HL$.
Principal causal effects are subgroup causal effects, where the subgroups are defined by (unions of) principal strata. Here we focus on the average principal causal effect for biomarker responders: 
\begin{equation}
\label{one}
\tau(b^\ast) = E(Y_i(1)-Y_i(0) \mid B_i(1) < b^\ast),
\end{equation}
which can be also written as weighted average of the average principal causal effects for patients in the $LL$ and $HL$ strata: $$\tau(b^\ast)= E(Y_i(1)-Y_i(0) \mid  G_i=LL) \frac{\pi_{LL}}{\pi_{LL}+\pi_{HL}} +E(Y_i(1)-Y_i(0) \mid G_i=HL) \frac{\pi_{HL}}{\pi_{LL}+\pi_{HL}},$$ where $\pi_g$, is the proportion of patients in stratum $g$,  $g=LL, HL$ (see \ref{app1.1e}).

Due to the fundamental problem of causal inference, we can only observe the outcomes for the patients under the assigned treatment arm. Assume that no baseline covariates are utilized, or equivalently that the analysis is conducted within cells defined by specific values of those covariates. Let $Z_i$ denote the observed treatment assignment with  $Z_i=1$  if unit $i$ is assigned to the new (active) treatment and $Z_i=0$ if unit $i$ is assigned to the control (placebo). For each unit $i$, we observe $B_i=B_i(Z_i)$ and  $Y_i=Y_i(Z_i)$. 
Therefore, we do not generally observe the principal strata membership $G_i$ for any unit, and the biomarker level under treatment is not observed for units assigned to the control arm. The observed groups defined by the observed treatment indicator and observed biomarker are mixtures of two latent principal strata as shown in Table~\ref{tab1}. 
\begin{table}
\caption{Observed groups defined by the observed treatment indicator and observed biomarker and possible latent principal strata. \label{tab1}}
$$
\begin{array}{ccc}
    Z_i & \mathrm{I}\{B_i < b^\ast\} & G_i  \\
      \hline  
      0&  0 & HH \cup HL\\
      0&  1 & LL \cup LH\\
      1&  0 & LH \cup HH\\
      1&  1 & LL \cup HL \\
      \hline
\end{array}
$$
\end{table}

In a randomized study, treatment assignment is independent of potential outcomes by design, $Z_i \perp B_i(0), B_i(1), Y_i(0), Y_i(1)$. 
Consequently, the principal stratum indicator $G_i$ has the same distribution in the treated and control groups, and the proportion of biomarker responders is identifiable: $P(B_i(1) < b^\ast)= \pi_{LL}+ \pi_{HL} = P(B_i < b^\ast \mid Z_i=1)$.
Identification of the causal estimand $\tau(b^\ast)$ nevertheless requires additional assumptions on the dependence structure of the potential outcomes. In particular,  
$$
\tau(b^\ast) = E(Y_i(1)-Y_i(0) \mid B_i(1) < b^\ast)  = E(Y_i \mid Z_i=1, B_i < b^\ast)- E(Y_i(0) \mid B_i(1) < b^\ast),
$$ 
where the first term on the right-hand side of the equality   follows from randomization, but the second term involves the joint distribution of  $Y_i(0)$ and $B_i(1)$, which are never jointly observed. Similarly, identification of the principal stratum proportions, $\pi_g$,
and the stratum specific  causal effects for $g=LL,HL, LH, HH$ requires additional assumptions on the dependence structure of the potential outcomes. 

In this paper, we do not impose additional structural assumptions. Instead, we investigate the sensitivity of the causal estimands to the association structure among the potential outcomes, treating the parameters governing dependence between potential outcomes under different treatment levels as sensitivity parameters. 

\subsection{Bounds on the average principal causal effect for biomarker responders}

We derive analytical expressions for the principal causal estimands of interest as function of correlation parameters among the potential outcomes, under the assumption that potential outcomes, $B_i(0), Y_i(0), B_i(1), Y_i(1)$, are independent and identically distributed random vectors across units with common joint distribution multivariate normal $N_4(
\mu,
\Sigma)$, with $\Sigma = D_\sigma R D_\sigma$, where:
\[
\mu =\begin{pmatrix}
\mu_{B(0)}\\[2pt]
\mu_{Y(0)}\\[2pt]
\mu_{B(1)}\\[2pt]
\mu_{Y(1)}
\end{pmatrix},
\qquad
D_\sigma = \begin{pmatrix}
\sigma_{B(0)} & 0 & 0 & 0\\
0 & \sigma_{Y(0)} & 0 & 0\\
0 & 0 & \sigma_{B(1)} & 0\\
0 & 0 & 0 & \sigma_{Y(1)}
\end{pmatrix},
\]
\[
R =\begin{pmatrix}
1 & \rho(B(0),Y(0)) & \rho(B(0),B(1)) & \rho(B(0),Y(1))\\
\rho(B(0),Y(0)) & 1 & \rho(B(1),Y(0)) & \rho(Y(0),Y(1))\\
\rho(B(0),B(1)) & \rho(B(1),Y(0)) & 1 & \rho(B(1),Y(1))\\
\rho(B(0),Y(1)) & \rho(Y(0),Y(1)) & \rho(B(1),Y(1)) & 1
\end{pmatrix}.
\]

Under randomization, the observed data identify the mean vector $\mu$, the standard deviations entering the matrix $D_\sigma$, and the within-treatment correlations  $\rho(B(z),Y(z))$ for $z=0,1$. 
In contrast, the cross-treatment correlations $\rho(B(0),B(1))$, $\rho(B(0),Y(1))$, $\rho(B(1),Y(0))$, and $\rho(Y(0),Y(1))$  are not identifiable without additional assumptions. We therefore treat these correlations as sensitivity parameters and examine how assumptions about their values affect the principal causal estimands. In particular, we focus on the average principal causal effect for biomarker responders,  $\tau(b^\ast)$. Analytical expressions for the remaining principal causal effects are provided in the Web Supplementary Material. 

Using the results in \cite{franco2024information}, under the normality assumption, the conditional distribution of $Y_i(1)-Y_i(0)\mid B_i(1)<b^\ast$ is skew normal with location parameter $\xi$, scale parameter $\omega$ and skewness parameter $\alpha$, where 
\[
\xi=\mu_{Y(1)}-\mu_{Y(0)},\qquad \omega=\sqrt{\sigma^2_{Y(1)} + \sigma^2_{Y(0)} - 2\sigma(Y(0),Y(1))}, \quad \text{and} \quad \alpha=- \dfrac{\rho(B(1),Y(1)-Y(0))}{\sqrt{1-\rho(B(1),Y(1)-Y(0))^2}}.
\] 
The estimand $\tau(b^\ast)$ in \eqref{one} corresponds to the mean of this skew-normal distribution:
\begin{equation}
\label{two}
\tau(b^\ast)= (\mu_{Y(1)}-\mu_{Y(0)}) + 
\frac{\phi \left(\frac{b^*-\mu_{B(1)}}{\sigma_{B(1)}} \right)}{\Phi \left(\frac{b^*-\mu_{B(1)}}{\sigma_{B(1)}} \right)} \left[\rho(B(1),Y(0))\sigma_{Y(0)} -\rho(B(1),Y(1))\sigma_{Y(1)} \right] 
\end{equation} 
where $\phi()$ and $\Phi()$ are the density function and cumulative distribution function of the standard normal distribution, respectively.

Note that the term $\phi(x)/\Phi(x)$ is positive and monotonically decreasing in $x$. The threshold $b^\ast$ determines the proportion of the target subgroup in the population. 
As $b^\ast$ increases, corresponding to a larger principal stratum of biomarker responders, also the treatment effect in the principal stratum gets closer to the overall effect as $\phi(x)/\Phi(x)$ goes towards $0$. One would expect that $\rho(B(1),Y(0))<\rho(B(1),Y(1))$ and $\rho(B(1),Y(0))>0$, so that when $\sigma_{Y(0)}=\sigma_{Y(1)}$, $\tau(b^\ast)$ is decreasing when $b^\ast$ gets smaller (indicating a better health outcome on treatment versus control as a lower outcome $Y$ is better).

Equation~\eqref{two} also makes explicit the dependence of the causal effect $\tau(b^\ast)$ on the cross-treatment correlation $\rho(B(1),Y(0))$, which cannot be determined from the data. No other cross-treatment correlations enter this estimand, which substantially simplifies the sensitivity analysis: it suffices to examine how causal conclusions vary with assumptions on $\rho(B(1),Y(0))$.
Moreover, because $\rho(B(1),Y(0))$ enters the estimand linearly, sensitivity can be quantified directly by evaluating the first derivative of
$\tau(b^\ast)$ with respect to $\rho(B(1),Y(0))$:
\begin{equation}
\label{three}
\dfrac{\partial\tau(b^\ast)}{\partial \rho(B(1),Y(0))}  %E(Y(1)-Y(0)\mid B(1)<b^*) 
= \dfrac{\phi\left(\frac{b^*-\mu_{B(1)}}{\sigma_{B(1)}}\right)}{\Phi\left( \frac{b^*-\mu_{B(1)}}{\sigma_{B(1)}}\right)} \times \sigma_{Y(0)}.
\end{equation}
Equation \eqref{three}, which can be interpreted as the sensitivity factor of $\tau(b^\ast)$ with respect to $\rho(B(1),Y(0))$, shows that this sensitivity is driven by two components: the variability of the control potential outcome for the primary outcome, $\sigma_{Y(0)}$, and the threshold $b^\ast$. Smaller variability in $Y(0)$ implies greater robustness of the estimand to assumptions on $\rho(B(1),Y(0))$. 

The choice of the threshold $b^\ast$ is typically guided by substantive clinical considerations. When $b^\ast$ is selected larger, the sensitivity is low, as expected, because the principal stratum effect then gets closer to the overall treatment effect, which is directly identified by randomization. When $b^\ast$ is selected small the sensitivity increases.

Because the estimand $\tau(b^\ast)$ depends linearly on $\rho(B(1),Y(0))$, and because in our setting lower values of both the biomarker and the clinical outcome are more favourable, it is substantively natural to restrict attention to positive values of $\rho(B(1),Y(0))$. Sharp bounds on $\tau(b^\ast)$ are then obtained by evaluating \eqref{two} at the extreme values $0$ and $1$. 
Formally 
\begin{equation*}
L(\tau(b^\ast)) \leq \tau(b^\ast) \leq U(\tau(b^\ast)) 
\end{equation*}
with 
\begin{eqnarray*}
L(\tau(b^\ast)) &=& (\mu_{Y(1)}-\mu_{Y(0)})-\frac{\phi\left(\dfrac{b^\ast-\mu_{B(1)}}{\sigma_{B(1)}}\right)}{\Phi\left( \dfrac{b^\ast-\mu_{B(1)}}{\sigma_{B(1)}}\right)}\left[\rho(B(1),Y(1))\sigma_{Y(1)}\right]\\
U(\tau(b^\ast)) &=& (\mu_{Y(1)}-\mu_{Y(0)})+\frac{\phi\left(\dfrac{b^\ast-\mu_{B(1)}}{\sigma_{B(1)}}\right)}{\Phi\left( \dfrac{b^\ast-\mu_{B(1)}}{\sigma_{B(1)}}\right)}\left[\sigma_{Y(0)} -\rho(B(1),Y(1))\sigma_{Y(1)}\right].
\end{eqnarray*}

The length of the interval is hence equal to the sensitivity factor in Equation \eqref{three}. Note that because typically $\sigma_{Y(0)}>\rho(B(1),Y(1))\sigma_{Y(1)}$ it means that the interval $[L(\tau(b^\ast),U(\tau(b^\ast))]$ will also cover the overall treatment difference $\mu_{Y(1)}-\mu_{Y(0)}$, rendering it difficult to assess whether or not the biomarker responder stratum has a smaller treatment difference than the overall population.

In many situations it is reasonable to assume $\rho(B(1),Y(0)) \in [0,\rho(B(1),Y(1))]$. This restriction leaves the lower bound unchanged, while the upper bound reduces to
\begin{eqnarray*}
U(\tau(b^\ast)) &=& (\mu_{Y(1)}-\mu_{Y(0)}) + 
\frac{\phi \left(\frac{b^*-\mu_{B(1)}}{\sigma_{B(1)}} \right)}{\Phi \left(\frac{b^*-\mu_{B(1)}}{\sigma_{B(1)}} \right)} \rho(B(1),Y(1))\left(\sigma_{Y(0)} - \sigma_{Y(1)} \right).
\end{eqnarray*}
This would narrow the interval considerably. However, whether the resulting interval still contains the overall treatment difference depends on the relative magnitudes of $\sigma_{Y(0)}$ and $\sigma_{Y(1)}$: the upper bound exceeds, coincides with, or falls below $\mu_{Y(1)}-\mu_{Y(0)}$ according as $\sigma_{Y(0)}>\sigma_{Y(1)}$, $\sigma_{Y(0)}=\sigma_{Y(1)}$, or $\sigma_{Y(0)}<\sigma_{Y(1)}$, respectively.

\section{Discussion and Conclusions}
We derive bounds for biomarker responder estimands under the assumption of joint multivariate normality of the potential outcomes, and without imposing any structural assumptions beyond randomization. The resulting bounds are sharp and simple, interpretable expressions in terms of the non-identifiable parameters, governing cross-treatment correlations between potential outcomes. In a practical setting the bounds are straightforward to calculate and can be used for sensitivity analyses.

When covariates predictive of either the intermediate or primary outcome are available, incorporating them can sharpen the bounds. Conditioning on baseline covariates associated with the potential outcomes is expected to reduce their variability, thereby enhancing the robustness of the estimand to assumptions regarding cross-treatment correlations.

The derivations here rely on multivariate normality, while in many situations the longer-term outcome may be a time-to-event variable. Additional complications exist for this situation, however we believe that the main insights provided by the case considered in this paper extend beyond the pure Gaussian setting. In particular, they highlight which cross-treatment correlations directly influence the estimand and therefore need to be considered in sensitivity analyses. This understanding can inform sensitivity analyses and help assess plausible dependence structures in more complex or non-normal settings, which we will consider in future work.

\bibliographystyle{plainnat}
\bibliography{biblio}

@article{korn2017assessing,
  title={Assessing treatment efficacy in the subset of responders in a randomized clinical trial},
  author={Korn, EL and Othus, M and Chen, T and Freidlin, B},
  journal={Annals of Oncology},
  volume={28},
  number={7},
  pages={1640--1647},
  year={2017},
  publisher={Elsevier}
}

@article{ridker2018relationship,
  title={Relationship of C-reactive protein reduction to cardiovascular event reduction following treatment with canakinumab: a secondary analysis from the {CANTOS} randomised controlled trial},
  author={Ridker, Paul M and MacFadyen, Jean G and Everett, Brendan M and Libby, Peter and Thuren, Tom and Glynn, Robert J and Kastelein, John and Koenig, Wolfgang and Genest, Jacques and Lorenzatti, Alberto and others},
  journal={The Lancet},
  volume={391},
  number={10118},
  pages={319--328},
  year={2018},
  publisher={Elsevier}
}

@article{hsia2011cardiovascular,
  title={Cardiovascular event reduction and adverse events among subjects attaining low-density lipoprotein cholesterol< 50 mg/dl with rosuvastatin: the JUPITER trial (Justification for the Use of Statins in Prevention: an Intervention Trial Evaluating Rosuvastatin)},
  author={Hsia, Judith and MacFadyen, Jean G and Monyak, John and Ridker, Paul M},
  journal={Journal of the American College of Cardiology},
  volume={57},
  number={16},
  pages={1666--1675},
  year={2011},
  publisher={American College of Cardiology Foundation Washington, DC}
}

@article{frangakis2002principal,
  title={Principal stratification in causal inference},
  author={Frangakis, Constantine E and Rubin, Donald B},
  journal={Biometrics},
  volume={58},
  number={1},
  pages={21--29},
  year={2002},
  publisher={Oxford University Press}
}

@article{mealli2011refreshing,
  title={A refreshing account of principal stratification.},
  author={Mealli, Fabrizia and Mattei, Alessandra},
  journal={International Journal of Biostatistics},
  volume={8},
  number={1},
  year={2011}
}

@article{angrist1996identification,
  title={Identification of causal effects using instrumental variables},
  author={Angrist, Joshua D and Imbens, Guido W and Rubin, Donald B},
  journal={Journal of the American statistical Association},
  volume={91},
  number={434},
  pages={444--455},
  year={1996},
  publisher={Taylor \& Francis}
}

@article{franco2024information,
  title={The information matrix of the bivariate extended skew-normal distribution},
  author={Franco, Stefano and Azzalini, Adelchi},
  journal={METRON},
  pages={1--25},
  year={2024},
  publisher={Springer}
}

@article{ICH2020,
  title={ICH E9(R1) Addendum on Estimands and Sensitivity Analysis in Clinical Trial},
  author={ICH},
  year={2020},
 
}

@incollection{mattei2023assessing,
  title={Assessing principal causal effects using principal score methods},
  author={Mattei, Alessandra and Forastiere, Laura and Mealli, Fabrizia},
  booktitle={Handbook of matching and weighting adjustments for causal inference},
  pages={313--348},
  year={2023},
  publisher={Chapman and Hall/CRC}
}

@article{jiang2021identification,
  title={Identification of causal effects within principal strata using auxiliary variables},
  author={Jiang, Zhichao and Ding, Peng},
  journal={Statistical Science},
  volume={36},
  number={4},
  pages={493--508},
  year={2021},
  publisher={Institute of Mathematical Statistics}
}

@article{bornkamp2020estimating,
  title={Estimating the treatment effect in a subgroup defined by an early post-baseline biomarker measurement in randomized clinical trials with time-to-event endpoint},
  author={Bornkamp, Bj{\"o}rn and Bermann, Georgina},
  journal={Statistics in Biopharmaceutical Research},
  year={2020},
  volume = {12},
  pages = {19--28}
}

@article{lipkovich2022using,
  title={Using principal stratification in analysis of clinical trials},
  author={Lipkovich, Ilya and Ratitch, Bohdana and Qu, Yongming and Zhang, Xiang and Shan, Mingyang and Mallinckrodt, Craig},
  journal={Statistics in Medicine},
  volume={41},
  number={19},
  pages={3837--3877},
  year={2022},
  publisher={Wiley Online Library}
}

@article{rubin1980randomization,
  title={Randomization analysis of experimental data: The Fisher randomization test comment},
  author={Rubin, Donald B},
  journal={Journal of the American statistical association},
  volume={75},
  number={371},
  pages={591--593},
  year={1980},
  publisher={JSTOR}
}

@article{arellano2022some,
  title={Some properties of the unified skew-normal distribution},
  author={Arellano-Valle, Reinaldo B and Azzalini, Adelchi},
  journal={Statistical Papers},
  volume={63},
  number={2},
  pages={461--487},
  year={2022},
  publisher={Springer}
}

@book{saltelli2008global,
  title={Global sensitivity analysis: the primer},
  author={Saltelli, Andrea and Ratto, Marco and Andres, Terry and Campolongo, Francesca and Cariboni, Jessica and Gatelli, Debora and Saisana, Michaela and Tarantola, Stefano},
  year={2008},
  publisher={John Wiley \& Sons}
}

@article{iooss2015review,
  title={A review on global sensitivity analysis methods},
  author={Iooss, Bertrand and Lema{\^\i}tre, Paul},
  journal={Uncertainty management in simulation-optimization of complex systems: algorithms and applications},
  pages={101--122},
  year={2015},
  publisher={Springer}
}

@article{owen2014sobol,
  title={Sobol'indices and Shapley value},
  author={Owen, Art B},
  journal={SIAM/ASA Journal on Uncertainty Quantification},
  volume={2},
  number={1},
  pages={245--251},
  year={2014},
  publisher={SIAM}
}

@article{song2016shapley,
  title={Shapley effects for global sensitivity analysis: Theory and computation},
  author={Song, Eunhye and Nelson, Barry L and Staum, Jeremy},
  journal={SIAM/ASA Journal on Uncertainty Quantification},
  volume={4},
  number={1},
  pages={1060--1083},
  year={2016},
  publisher={SIAM}
}

@article{shapley1953value,
  title={A value for n-person games},
  author={Shapley, Lloyd S and others},
  year={1953},
  publisher={Princeton University Press Princeton}
}

@article{bornkamp2021principal,
  title={Principal stratum strategy: potential role in drug development},
  author={Bornkamp, Bj{\"o}rn and Rufibach, Kaspar and Lin, Jianchang and Liu, Yi and Mehrotra, Devan V and Roychoudhury, Satrajit and Schmidli, Heinz and Shentu, Yue and Wolbers, Marcel},
  journal={Pharmaceutical Statistics},
  volume={20},
  number={4},
  pages={737--751},
  year={2021},
  publisher={Wiley Online Library}
}

@article{sepin2025applying,
  title={Applying the principal stratum strategy in equivalence trials: a case study},
  author={Sepin, Jerome and Debray, Thomas PA and Wei, Wei and Ebbers, Hans C and Fernandez-Mendivil, Cristina and Mitroiu, Marian},
  journal={Pharmaceutical Statistics},
  volume={24},
  number={3},
  pages={e70008},
  year={2025},
  publisher={Wiley Online Library}
}

@article{wang2023sensitivity,
  title={Sensitivity analyses for the principal ignorability assumption using multiple imputation},
  author={Wang, Craig and Zhang, Yufen and Mealli, Fabrizia and Bornkamp, Bj{\"o}rn},
  journal={Pharmaceutical Statistics},
  volume={22},
  number={1},
  pages={64--78},
  year={2023},
  publisher={Wiley Online Library}
}

\appendix

\setcounter{equation}{0}
\renewcommand{\theequation}{S\arabic{equation}}
\renewcommand{\theHequation}{appendix.\arabic{equation}}

\section*{Appendix}

\section{Average causal effect within principal strata \label{app1}}

Building on the results of \cite{arellano2022some}, and under the assumption of normality, the conditional distributions of $Y_i(1)-Y_i(0) \mid G_i=g$, $g=LL, HL, LH, HH$ are unified-skew normal with parameters specified below.

Henceforth, $\phi(\cdot)$ and $\Phi(\cdot)$ denote the probability density function and cumulative distribution function of the standard normal distribution, respectively, while $\Phi_2(\tau; 0, \Gamma)$ denotes the cumulative distribution function of a bivariate normal distribution with mean vector zero and covariance matrix $\Gamma$, evaluated at $\tau$.

\subsection{Always below-threshold principal stratum \label{app1.1a}}
 
The conditional distribution of $Y_i(1)-Y_i(0) \mid B_i(0)<b^*, B_i(1)<b^*$ is unified-skew normal with parameters:
$$ \xi = \mu_{Y(1)}-\mu_{Y(0)}, \quad
\omega = \sqrt{\sigma^2_{Y(1)} + \sigma^2_{Y(0)}- 2\,\sigma\!\left(Y(0),Y(1)\right)},$$ $$ \delta = \begin{pmatrix}
-\rho\!\left(B(0),Y(1)-Y(0)\right) \\
-\rho\!\left(B(1),Y(1)-Y(0)\right)
\end{pmatrix}, \qquad
\tau = \begin{pmatrix}
\tau_0 \\
\tau_1
\end{pmatrix}, \quad
\tau_z =\frac{b^*-\mu_{B(z)}}{\sigma_{B(z)}}, \quad z\in\{0,1\}, $$ and $$ \Gamma = \begin{pmatrix}
1 & \rho\!\left(B(0),B(1)\right) \\
\rho\!\left(B(0),B(1)\right) & 1
\end{pmatrix}.$$

The estimand $\tau_{LL}(b^*)$ corresponds to the mean of this unified-skew normal distribution:
\begin{equation}
\label{four}
\begin{aligned}
    \tau_{LL}(b^*) &= (\mu_{Y(1)}-\mu_{Y(0)}) \\ & -\frac{[\sigma_{Y(1)}\rho(B(0),Y(1))-\sigma_{Y(0)}\rho(B(0),Y(0))]\phi(\tau_0)\Phi \left(\frac{\tau_1 - \rho(B(0),B(1))\tau_0}{\sqrt{1-\rho(B(0),B(1))^2}} \right)}{\Phi_2(\tau; 0, \Gamma)} \\  & -\frac{[\sigma_{Y(1)}\rho(B(1),Y(1))-\sigma_{Y(0)}\rho(B(1),Y(0))]\phi(\tau_1)\Phi \left( \frac{\tau_0 -\rho(B(0),B(1))\tau_1}{\sqrt{1-\rho(B(0),B(1))^2}}\right)}{\Phi_2(\tau; 0, \Gamma)}.
\end{aligned}
\end{equation}

\subsection{Treatment-induced below-threshold principal stratum \label{app1.1b}}

The conditional distribution of $Y_i(1)-Y_i(0) \mid B_i(0)\ge b^*, B_i(1)<b^*$ is unified-skew normal with parameters:
$$ \xi = \mu_{Y(1)}-\mu_{Y(0)}, \quad \omega = \sqrt{\sigma^2_{Y(1)} + \sigma^2_{Y(0)}- 2\,\sigma\!\left(Y(0),Y(1)\right)},$$ $$ \delta = \begin{pmatrix}
\rho\!\left(B(0),Y(1)-Y(0)\right) \\
-\rho\!\left(B(1),Y(1)-Y(0)\right)
\end{pmatrix}, \qquad
\tau=\begin{pmatrix}
-\tau_0 \\
\tau_1
\end{pmatrix}, \quad
\tau_z = \frac{b^*-\mu_{B(z)}}{\sigma_{B(z)}}, \quad z\in\{0,1\}, $$ and $$ \Gamma=\begin{pmatrix}
1 & -\rho\!\left(B(0),B(1)\right) \\
-\rho\!\left(B(0),B(1)\right) & 1
\end{pmatrix}.$$

The estimand $\tau_{HL}(b^*)$ corresponds to the mean of this unified-skew normal distribution:
\begin{equation}
\label{five}
\begin{aligned}
    \tau_{HL}(b^*) &= (\mu_{Y(1)}-\mu_{Y(0)}) \\ & +\frac{[\sigma_{Y(1)}\rho(B(0),Y(1))-\sigma_{Y(0)}\rho(B(0),Y(0))]\phi(-\tau_0)\Phi \left(\frac{\tau_1 - \rho(B(0),B(1))\tau_0}{\sqrt{1-\rho(B(0),B(1))^2}} \right)}{\Phi_2(\tau; 0, \Gamma)} \\  & -\frac{[\sigma_{Y(1)}\rho(B(1),Y(1))-\sigma_{Y(0)}\rho(B(1),Y(0))]\phi(\tau_1)\Phi \left( \frac{-\tau_0 +\rho(B(0),B(1))\tau_1}{\sqrt{1-\rho(B(0),B(1))^2}}\right)}{\Phi_2(\tau; 0, \Gamma)}.
\end{aligned}
\end{equation}

\subsection{Treatment-induced above-threshold principal stratum \label{app1.1c}}

The conditional distribution of $Y_i(1)-Y_i(0) \mid B_i(0)< b^*, B_i(1)\ge b^*$ is unified-skew normal with parameters:
$$ \xi = \mu_{Y(1)}-\mu_{Y(0)}, \quad
\omega = \sqrt{\sigma^2_{Y(1)} + \sigma^2_{Y(0)}- 2\,\sigma\!\left(Y(0),Y(1)\right)},$$ $$ \delta =
\begin{pmatrix}
-\rho\!\left(B(0),Y(1)-Y(0)\right) \\
\rho\!\left(B(1),Y(1)-Y(0)\right)
\end{pmatrix}, \qquad
\tau=\begin{pmatrix}
\tau_0 \\
-\tau_1
\end{pmatrix}, \quad
\tau_z = \frac{b^*-\mu_{B(z)}}{\sigma_{B(z)}}, \quad z\in\{0,1\}, $$ and $$ \Gamma = \begin{pmatrix}
1 & -\rho\!\left(B(0),B(1)\right) \\
-\rho\!\left(B(0),B(1)\right) & 1
\end{pmatrix}.$$

The estimand $\tau_{LH}(b^*)$ corresponds to the mean of this unified-skew normal distribution:
\begin{equation}
\label{six}
\begin{aligned}
    \tau_{LH}(b^*) &= (\mu_{Y(1)}-\mu_{Y(0)}) \\ & -\frac{[\sigma_{Y(1)}\rho(B(0),Y(1))-\sigma_{Y(0)}\rho(B(0),Y(0))]\phi(\tau_0)\Phi \left(\frac{-\tau_1 + \rho(B(0),B(1))\tau_0}{\sqrt{1-\rho(B(0),B(1))^2}} \right)}{\Phi_2(\tau; 0, \Gamma)} \\  & + \frac{[\sigma_{Y(1)}\rho(B(1),Y(1))-\sigma_{Y(0)}\rho(B(1),Y(0))]\phi(-\tau_1)\Phi \left( \frac{\tau_0 -\rho(B(0),B(1))\tau_1}{\sqrt{1-\rho(B(0),B(1))^2}}\right)}{\Phi_2(\tau; 0, \Gamma)}.
\end{aligned}
\end{equation}

\subsection{Never below-threshold principal stratum \label{app1.1d}}
The conditional distribution of $Y_i(1)-Y_i(0) \mid B_i(0)\ge b^*, B_i(1)\ge b^*$ is unified-skew normal with parameters:
$$ \xi = \mu_{Y(1)}-\mu_{Y(0)}, \quad \omega = \sqrt{\sigma^2_{Y(1)} + \sigma^2_{Y(0)} - 2\,\sigma\!\left(Y(0),Y(1)\right)},$$ $$ \delta = \begin{pmatrix}
\rho\!\left(B(0),Y(1)-Y(0)\right) \\
\rho\!\left(B(1),Y(1)-Y(0)\right)
\end{pmatrix}, \qquad
\tau = \begin{pmatrix}
-\tau_0 \\
-\tau_1
\end{pmatrix},\quad
\tau_z=\frac{b^*-\mu_{B(z)}}{\sigma_{B(z)}},\quad z\in\{0,1\}, $$ and $$ \Gamma =\begin{pmatrix}
1 & \rho\!\left(B(0),B(1)\right) \\
\rho\!\left(B(0),B(1)\right) & 1
\end{pmatrix}.$$

The estimand $\tau_{HH}(b^*)$ corresponds to the mean of this unified-skew normal distribution:
\begin{equation}
\label{seven}
\begin{aligned}
    \tau_{HH}(b^*) &= (\mu_{Y(1)}-\mu_{Y(0)}) \\ & +\frac{[\sigma_{Y(1)}\rho(B(0),Y(1))-\sigma_{Y(0)}\rho(B(0),Y(0))]\phi(-\tau_0)\Phi \left(\frac{-\tau_1 + \rho(B(0),B(1))\tau_0}{\sqrt{1-\rho(B(0),B(1))^2}} \right)}{\Phi_2(\tau; 0, \Gamma)} \\  & + \frac{[\sigma_{Y(1)}\rho(B(1),Y(1))-\sigma_{Y(0)}\rho(B(1),Y(0))]\phi(-\tau_1)\Phi \left( \frac{-\tau_0 +\rho(B(0),B(1))\tau_1}{\sqrt{1-\rho(B(0),B(1))^2}}\right)}{\Phi_2(\tau; 0, \Gamma)}.
\end{aligned}
\end{equation}

\subsection{Responders estimand as a weighted average of principal causal effects \label{app1.1e}}
As discussed in \eqref{one}, the average principal causal effect for biomarker responders, \(\tau(b^\ast)\), can be written as a weighted average of \(\tau_{LL}(b^\ast)\) and \(\tau_{HL}(b^\ast)\). The expression in \eqref{two}, employed for sensitivity analysis, can be derived from the results presented above. 

Formally, define \(\rho_{B}=\rho(B(0),B(1))\). We have 
\(p(B(1)<b^*)=\Phi(\tau_1)\), \(p(B(0)<b^*,B(1)<b^*)=\Phi_2((\tau_0,\tau_1);0,\Gamma_{+})\), and \(p(B(0)\ge b^*, B(1)<b^*)=p(-B(0)<-b^*,B(1)<b^*)=\Phi_2((-\tau_0,\tau_1); 0, \Gamma_{-})=\Phi(\tau_1)-\Phi_2((\tau_0,\tau_1);0,\Gamma_{+})\), where
$$ \Gamma_{+}=\begin{pmatrix}
1 & \rho_B \\
\rho_B & 1
\end{pmatrix} \quad 
\Gamma_{-}=\begin{pmatrix}
1 & -\rho_B \\
-\rho_B & 1
\end{pmatrix}.$$
Then
\begin{align*}
    \tau(b^\ast) &= \tau_{LL}(b^\ast) \times p(B(0)<b^*|B(1)<b^*) + \tau_{HL}(b^\ast) \times p(B(0)>=b^*|B(1)<b^*) \\
    &=\frac{\tau_{LL}(b^\ast) \times p(B(0)<b^*,B(1)<b^*)}{p(B(1)<b^*)} + \frac{\tau_{HL}(b^\ast) \times p(B(0)>=b^*,B(1)<b^*)}{p(B(1)<b^*)} \\
    &= \Bigg[(\mu_{Y(1)}-\mu_{Y(0)}) \\ & -\frac{[\sigma_{Y(1)}\rho(B(0),Y(1))-\sigma_{Y(0)}\rho(B(0),Y(0))]\phi(\tau_0)\Phi \left(\frac{\tau_1 - \rho_{B}\tau_0}{\sqrt{1-\rho_B^2}} \right)}{\Phi_2((\tau_0,\tau_1);0,\Gamma_{+})} \\  & -\frac{[\sigma_{Y(1)}\rho(B(1),Y(1))-\sigma_{Y(0)}\rho(B(1),Y(0))]\phi(\tau_1)\Phi \left( \frac{\tau_0 -\rho_{B}\tau_1}{\sqrt{1-\rho_B^2}}\right)}{\Phi_2((\tau_0,\tau_1);0,\Gamma_{+})} \Bigg] \times \frac{\Phi_2((\tau_0,\tau_1);0,\Gamma_{+})}{\Phi(\tau_1)} \\
    & + \Bigg[(\mu_{Y(1)}-\mu_{Y(0)}) \\ & +\frac{[\sigma_{Y(1)}\rho(B(0),Y(1))-\sigma_{Y(0)}\rho(B(0),Y(0))]\phi(-\tau_0)\Phi \left(\frac{\tau_1 - \rho_B\tau_0}{\sqrt{1-\rho_B^2}} \right)}{\Phi_2((-\tau_0,\tau_1);0,\Gamma_{-})} \\  & -\frac{[\sigma_{Y(1)}\rho(B(1),Y(1))-\sigma_{Y(0)}\rho(B(1),Y(0))]\phi(\tau_1)\Phi \left( \frac{-\tau_0 +\rho_B\tau_1}{\sqrt{1-\rho_B^2}}\right)}{\Phi_2((-\tau_0,\tau_1);0,\Gamma_{-})} \Bigg] \times \frac{\Phi_2((-\tau_0,\tau_1);0,\Gamma_{-})}{\Phi(\tau_1)} \\
    &=(\mu_{Y(1)}-\mu_{Y(0)})\frac{\Phi_2((\tau_0,\tau_1);0,\Gamma_{+})}{\Phi(\tau_1)}-\frac{[\sigma_{Y(1)}\rho(B(0),Y(1))-\sigma_{Y(0)}\rho(B(0),Y(0))]\phi(\tau_0)\Phi \left(\frac{\tau_1 - \rho_B\tau_0}{\sqrt{1-\rho_B^2}} \right)}{\Phi(\tau_1)}\\
    &-\frac{[\sigma_{Y(1)}\rho(B(1),Y(1))-\sigma_{Y(0)}\rho(B(1),Y(0))]\phi(\tau_1)\Phi \left( \frac{\tau_0 -\rho_B\tau_1}{\sqrt{1-\rho_B^2}}\right)}{\Phi(\tau_1)} + \\
    &+(\mu_{Y(1)}-\mu_{Y(0)})\times \frac{\Phi(\tau_1)-\Phi_2((\tau_0,\tau_1);0,\Gamma_{+})}{\Phi(\tau_1)} \\
    &+ \frac{[\sigma_{Y(1)}\rho(B(0),Y(1))-\sigma_{Y(0)}\rho(B(0),Y(0))]\phi(-\tau_0)\Phi \left(\frac{\tau_1 - \rho_B\tau_0}{\sqrt{1-\rho_B^2}} \right)}{\Phi(\tau_1)} - \\
    &-\frac{[\sigma_{Y(1)}\rho(B(1),Y(1))-\sigma_{Y(0)}\rho(B(1),Y(0))]\phi(\tau_1)\Phi \left( \frac{-\tau_0 +\rho_B\tau_1}{\sqrt{1-\rho_B^2}}\right)}{\Phi(\tau_1)} \\ 
    &= (\mu_{Y(1)}-\mu_{Y(0)})-[\sigma_{Y(1)}\rho(B(1),Y(1))-\sigma_{Y(0)}\rho(B(1),Y(0))]\frac{\phi(\tau_1)}{\Phi(\tau_1)}\underbrace{\left[\Phi\left(\frac{\tau_0-\rho_B\tau_1}{\sqrt{1-\rho_B^2}}\right)+\Phi\left(\frac{-\tau_0+\rho_B\tau_1}{\sqrt{1-\rho_B^2}}\right)\right]}_{=\,1}\\
    &= (\mu_{Y(1)}-\mu_{Y(0)})-\frac{\phi(\tau_1)}{\Phi(\tau_1)}[\sigma_{Y(1)}\rho(B(1),Y(1))-\sigma_{Y(0)}\rho(B(1),Y(0))] \\
    &= (\mu_{Y(1)}-\mu_{Y(0)})+\frac{\phi\left(\frac{b^\ast-\mu_{B(1)}}{\sigma_{B(1)}}\right)}{\Phi\left(\frac{b^\ast-\mu_{B(1)}}{\sigma_{B(1)}}\right)}[\sigma_{Y(0)}\rho(B(1),Y(0))-\sigma_{Y(1)}\rho(B(1),Y(1))].
\end{align*}

\section{Global sensitivity analysis \label{app2}}

To better understand the role of the non-identifiable parameters of the model, we study the sensitivity of the causal effect within each principal stratum. Here we focus on the effect in the principal stratum $\{i: G_i=LL\}$:
$$ 
\tau_{LL}(b^*) = E(Y_i(1)-Y_i(0) \mid B_i(0)<b^*,B_i(1)<b^*).
$$
The sensitivity parameters involved are the same across principal strata, and they enter the corresponding stratum-specific effects in a closely related manner. Consequently, the structure of the sensitivity analysis developed in the next section can be extended with minimal modifications to other principal strata.

By linearity of expectation,
\begin{equation}
\label{eight}
\tau_{LL}(b^*)= E(Y_i(1)\mid B_i(0)<b^*,B_i(1)<b^*)- E(Y_i(0) \mid B_i(0)<b^*,B_i(1)<b^*).
\end{equation}
Equation~\eqref{eight} highlights that the effect of interest depends on two conditional means, each involving a joint distribution of three potential outcomes. 
Specifically, the first term $E(Y_i(1)\mid B_i(0)<b^*,B_i(1)<b^*)$ depends on the joint distribution of $(B_i(0), B_i(1), Y_i(1))$. Under our multivariate normal specification, this distribution is characterized by the expected values and variances of $B_i(0)$, $B_i(1)$ and $Y_i(1)$, and by the correlations $\rho(B(0),B(1)), \rho(B(0),Y(1))$, and $\rho(B(1),Y(1))$. While $\rho(B(1),Y(1))$ is identifiable from the treated group (under randomization), the correlations $\rho(B(0),B(1))$ and $\rho(B(0),Y(1))$ are not identifiable, because they involve pairs of potential outcomes that are never jointly observed for the same unit. Analogous considerations apply to the second term on the right hand of Equation~\eqref{eight}. Therefore, the lack of identification of $\tau_{LL}(b^*)$ arises entirely from correlations linking potential outcomes under different treatment assignments.

Although the above results make explicit how the non-identifiable parameters enter the estimand, the analytical form of $\tau_{LL}(b^*)$ makes the role of the sensitivity parameters difficult to disentangle. Unlike $\tau(b^*)$, the analytical expression for $\tau_{LL}(b^*)$ involves multiple non-identifiable correlation parameters. These parameters not only interact with each other, but $\rho(B(0),B(1))$ also appears in a non-monotone form. As a consequence, local sensitivity analyses based on partial derivatives provide limited insight, and deriving analytical sharp bounds becomes intractable. To address this challenge, we adopt a global sensitivity analysis framework based on variance decomposition. This approach provides a systematic way to assess how uncertainty in each cross-treatment correlation parameter propagates to the estimand.

\subsection{Shapley effects \label{app2.2a}}
Global sensitivity analysis is a framework to quantify how uncertainty in model inputs propagates to the variability of a model output. Variance-based methods decompose the total variance of the output into contributions attributable to each input and their interactions, yielding interpretable sensitivity measures such as Sobol' indices \citep{saltelli2008global, iooss2015review}.

Standard Sobol' indices are defined under the assumption of independent inputs. When inputs are dependent, their interpretation becomes problematic and direct application of the standard Sobol's indices may lead to misleading conclusions \citep{song2016shapley}. Shapley effects extend variance-based sensitivity analysis to dependent inputs by providing a variance decomposition that remains valid under arbitrary dependence structures \citep{owen2014sobol, song2016shapley}. Originating from cooperative game theory \citep{shapley1953value}, Shapley effects attribute the total output variance to each input by averaging its marginal contribution over all possible coalitions of inputs.

Formally, let $Y$ denote the outcome variable of interest, assumed to be a function of $k$ input variables $X_1,\dots,X_k$, and denote by $\text{var}(Y)$ its total variance. The Shapley effect of input $X_j$ is defined as
$$
\eta_j=\sum_{S \subseteq \{1,...,k\} \setminus \{j\}} \frac{|S|!(k-|S|-1)!}{k!} \left(\text{var}(E(Y\mid X_{S \cup \{j\}})) - \text{var}(E(Y\mid X_S))\right),
$$
which measures the average marginal contribution of $X_j$ to the total variance of $Y$ across all possible input orderings.

In our framework, the estimand can be written as $$\tau_{LL}(b^*)=f\big(\rho(B(0),B(1)),\rho(B(0),Y(1)),\rho(B(1),Y(0)),\rho(Y(0),Y(1))\big),$$
where the analytical form of $f(\cdot)$ is given in Equation~\eqref{four}. These cross-treatment correlations are not identifiable from observed data and must therefore be treated as sensitivity parameters. Importantly, these parameters are not free to vary independently. Any admissible combination must define a valid correlation matrix and therefore satisfy positive semi-definiteness constraints. Consequently, the sensitivity parameters are dependent, and their influence on the estimand must be evaluated over the constrained parameter space.

To simplify notation, we denote by $\eta_{BB}, \eta_{01}, \eta_{10}$, and $\eta_{YY}$ the Shapley effects associated with $\rho(B(0),B(1))$, $\rho(B(0),Y(1))$, $\rho(B(1),Y(0))$, and $\rho(Y(0),Y(1))$, respectively.
Their Shapley effects provide a variance decomposition of the uncertainty in $\tau_{LL}(b^*)$ induced by the joint variation of the cross-treatment correlations. In particular, Shapley effects sum to the total variance \citep{song2016shapley},
\[
\eta_{BB} + \eta_{01} + \eta_{10} + \eta_{YY} = \text{var}\big(\tau_{LL}(b^*)\big),
\]
so that each effect can be interpreted as the share of total variance attributable to the corresponding sensitivity parameter. 

Finally, we note that the analytical expression of $\tau_{LL}(b^*)$ does not depend on $\rho(Y(0),Y(1))$. Its Shapley effect, $\eta_{YY}$, is therefore expected to be zero (up to numerical error), providing an internal consistency check for the implementation.

\subsection{Scenario-based sensitivity analysis \label{app2.2b}}
The sensitivity of $\tau_{LL}(b^*)$ to the cross-treatment correlations is modulated by identifiable parameters entering Equation~\eqref{four}, including the marginal distributions of the potential outcomes and the threshold $b^*$. The relative contribution of each non-identifiable correlation parameter is therefore not intrinsic to the estimand alone, but depends on these identifiable components.

To account for this dependence, we evaluate Shapley effects across a collection of scenarios obtained by varying selected identifiable parameters while holding the remaining components of the joint multivariate normal specification fixed. In particular, we vary the threshold $b^*$ and the marginal standard deviations of the primary outcome, $\sigma_{Y(0)}$ and $\sigma_{Y(1)}$, as these quantities directly modulate the magnitude of the sensitivity terms in Equation~\eqref{four}.

All other parameters are kept constant across scenarios. The biomarker standard deviations are taken equal, $\sigma_{B(0)}=\sigma_{B(1)}$, without loss of generality. The biomarker means are chosen such that $\mu_{B(1)}<\mu_{B(0)}$, reflecting a setting in which the treatment is expected to reduce the biomarker. The marginal means $\mu_{Y(0)}$ and $\mu_{Y(1)}$ are fixed and determine the overall treatment effect, but do not directly affect the sensitivity of the estimand to the cross-treatment correlations. Finally, all correlation parameters that are identifiable under the model, $\rho(B(0),Y(0))$ and $\rho(B(1),Y(1))$, are fixed to moderate values and kept constant across scenarios.

\begin{table} 
\caption{Results from Global Sensitivity Analysis with Shapley effects across several scenarios. Shapley effects are normalized to sum to one.}
\label{tab:shapley_res}
\centering
\begin{tabular}{c cc cccc c}
\toprule
$\pi_{LL}$ & $\sigma_{Y(0)}$ & $\sigma_{Y(1)}$ 
& $\tilde{\eta}_{BB}$ & $\tilde{\eta}_{01}$ & $\tilde{\eta}_{10}$ & $\tilde{\eta}_{YY}$ 
& $\text{var}(\tau_{LL}(b^*))$\\
\midrule
\multirow{5}{*}{0.25} 
& 0.5 & 0.5 & 0.0514 & 0.6401 & 0.2948 & 0.0136 & 0.1290\\
& 1.0 & 1.0 & 0.0443 & 0.6352 & 0.3048 & 0.0157 & 0.2321\\
& 2.0 & 2.0 & 0.0414 & 0.6367 & 0.3097 & 0.0122 & 0.5049\\
& 1.5 & 1.0 & 0.0623 & 0.4438 & 0.4878 & 0.0061 & 0.2684\\
& 1.0 & 1.5 & 0.0545 & 0.7659 & 0.1696 & 0.0099 & 0.3637\\
\midrule
\multirow{5}{*}{0.50} 
& 0.5 & 0.5 & 0.0145 & 0.7106 & 0.2583 & 0.0166 & 0.0387\\
& 1.0 & 1.0 & 0.0174 & 0.7099 & 0.2606 & 0.0121 & 0.0746\\
& 2.0 & 2.0 & 0.0173 & 0.7174 & 0.2531 & 0.0122 & 0.1610\\
& 1.5 & 1.0 & 0.0237 & 0.5340 & 0.4267 & 0.0157 & 0.0937\\
& 1.0 & 1.5 & 0.0208 & 0.8369 & 0.1287 & 0.0136 & 0.1090\\
\midrule
\multirow{5}{*}{0.75} 
& 0.5 & 0.5 & 0.0141 & 0.7767 & 0.1956 & 0.0136 & 0.0106\\
& 1.0 & 1.0 & 0.0058 & 0.7843 & 0.2013 & 0.0086 & 0.0192\\
& 2.0 & 2.0 & 0.0088 & 0.7822 & 0.1901 & 0.0189 & 0.0389\\
& 1.5 & 1.0 & 0.0167 & 0.6237 & 0.3459 & 0.0137 & 0.0199\\
& 1.0 & 1.5 & 0.0232 & 0.8769 & 0.0894 & 0.0106 & 0.0336\\
\bottomrule
\end{tabular}
\end{table}

\begin{figure}[t]
\centerline{\includegraphics[width=30pc,height=18.87pc]{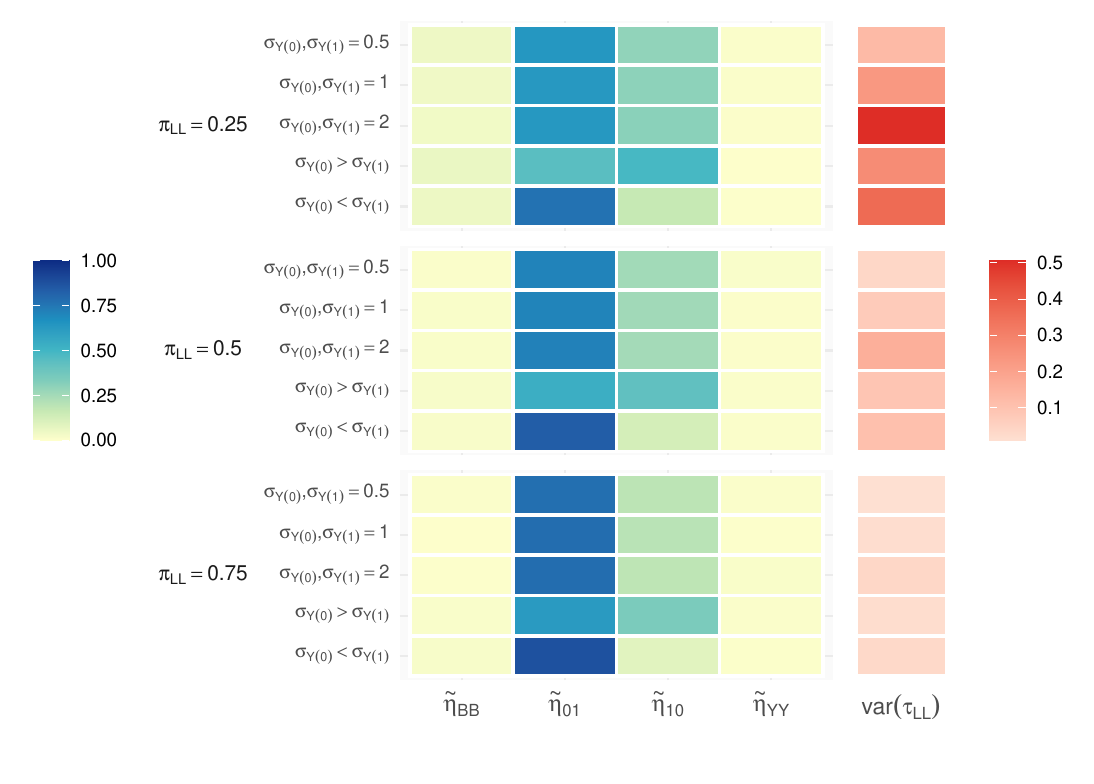}}
\caption{Global sensitivity analysis results of \(\tau_{LL}(b^\ast)\). Left (blue): Normalized Shapley effects. \(\pi_{LL}\), \(\sigma_{Y(0)}\), and \(\sigma_{Y(1)}\) are varied across scenarios. Right (red): Total variance of the estimand.\label{fig1}}
\end{figure}

Table~\ref{tab:shapley_res} reports the normalized Shapley effects of the four cross-treatment correlation parameters across 15 scenarios. Figure~\ref{fig1} visualizes these indices through a heatmap, alongside the corresponding total variability of \(\tau_{LL}(b^\ast)\).

First, in the scenarios where $\sigma_{Y(0)}=\sigma_{Y(1)}$, the relative contributions of the correlation parameters, measured by the Shapley effects, remain essentially unchanged as the magnitude of the variability of $Y(0)$ and $Y(1)$ increases. This is consistent with the fact that, when the standard deviations are equal, the sensitivity terms in Equation~\eqref{four} scale proportionally, resulting in a variance increase without altering the relative importance of each input.

Second, in the asymmetric scenarios where $\sigma_{Y(1)} \neq \sigma_{Y(0)}$, a shift in the hierarchy of importance is observed. When $\sigma_{Y(1)}>\sigma_{Y(0)}$, the Shapley effect $\eta_{01}$ increases substantially while $\eta_{10}$ decreases, and the opposite pattern occurs when $\sigma_{Y(1)}<\sigma_{Y(0)}$. This reflects the fact that the two terms enter the analytical expression of $\tau_{LL}(b^*)$ multiplied by the corresponding outcome standard deviations, so breaking the symmetry changes the relative influence of these sensitivity parameters.

Third, both the total variability and the relative contributions of the cross-treatment correlations are affected by the size of the principal stratum, $\pi_{LL}$. As $\pi_{LL}$ increases, corresponding to larger values of $b^\ast$, the variance of $\tau_{LL}(b^*)$ generally decreases. This is consistent with the fact that, as the stratum becomes less selective, the stratum-specific estimand approaches the overall treatment effect, which does not depend on the cross-treatment correlations.

Finally, across almost all scenarios, the sensitivity of $\tau_{LL}(b^\ast)$ is primarily driven by $\eta_{01}$. This appears to reflect the mean structure imposed on the intermediate outcome, $\mu_{B(1)}<\mu_{B(0)}$, which typically implies $\tau_1>\tau_0$. As a consequence, the factor multiplying $\rho(B(1),Y(0))$ is generally more attenuated than that of $\rho(B(0),Y(1))$, mainly through the asymmetric factors involving $\phi(\tau_1)$ and $\phi(\tau_0)$. Although the two correlations enter Equation~\eqref{four} in a formally symmetric way, the asymmetry in the distributions of $B(0)$ and $B(1)$ induces a structural difference in their influence on the estimand. In particular, the estimand becomes more sensitive to the association between the biomarker outcome under control and the primary outcome under treatment, providing a plausible explanation for the dominant contribution of $\eta_{01}$ in the results. Moreover, as $\pi_{LL}$ increases, the Shapley effects indicate a stronger relative concentration of sensitivity on $\eta_{01}$. This should, however, be interpreted as a relative feature, since the total variance of $\tau_{LL}(b^\ast)$ simultaneously decreases.

\end{document}